\documentclass[aps,prl,twocolumn,superscriptaddress,nofootinbib]{revtex4-2}
\usepackage{amsmath,amssymb}
\usepackage[colorlinks=true,linkcolor=blue,citecolor=blue,urlcolor=blue]{hyperref}

\newcommand{\gf}{\mathfrak g}
\newcommand{\gft}{\tilde{\mathfrak g}}
\newcommand{\hf}{\mathfrak h}
\newcommand{\hft}{\tilde{\mathfrak h}}
\newcommand{\Jf}{\mathfrak J}
\newcommand{\Jft}{\tilde{\mathfrak J}}
\newcommand{\calA}{\mathcal A}
\newcommand{\calE}{\mathcal E}
\newcommand{\calD}{\mathcal D}
\newcommand{\Tm}{\mathcal T}
\newcommand{\rM}{r_{M}}
\newcommand{\rQ}{r_{Q}}
\newcommand{\rv}{\varrho}
\newcommand{\Nn}[1]{\mathcal N_{#1}}
\newcommand{\bl}{\boldsymbol\ell}
\newcommand{\bk}{\mathbf k}
\newcommand{\rb}{\bar r}
\newcommand{\Gm}[1]{\Gamma\!\big(#1\big)}
\newcommand{\lv}[1]{|\bl|^{#1}}
\newcommand{\nab}{\nabla^2}\newcommand{\dd}{\mathrm d}
\newcommand{\calV}{\mathcal V}
\newcommand{\Mref}[1]{Eq.~(\ref{#1}) of the main text}

\begin{document}

%TC:ignore
\title{Iterative Solution of the Reissner--Nordstr\"om Metric to All Orders}

\author{Xinguang Chen}
\affiliation{William H.~Miller III Department of Physics and Astronomy, Johns Hopkins University, 3400 North Charles Street, Baltimore, Maryland, 21218, USA}
\author{Kanghoon Lee}
\affiliation{Quantum Universe Center, Korea Institute for Advanced Study, 85 Hoegi-ro, Dongdaemun-Gu, Seoul 02455, Korea}

\begin{abstract}
Applying quantum field theory methods to Einstein--Maxwell theory, we derive the Reissner--Nordstr\"om metric order by order in Newton's constant. Iterating the recursion from the Einstein and Maxwell equations, we derive the known metric in harmonic gauge to all orders. The electromagnetic field acts as an extended source at every order. We discuss the relation between the convergence radius of the series solution and the location of the horizon, including the extremal and super-extremal cases, and the restoration of the exact metric via Borel summation. 
\end{abstract}

\maketitle
%TC:endignore
\textit{Introduction.}--- 
Recent progress in gravitational-wave physics~\cite{LIGOScientific:2016aoc} has established the post-Minkowskian (PM) expansion, the expansion of general relativity (GR) in Newton's constant $G$ around Minkowski space at arbitrary velocities, as a main tool. Much of this progress has come from quantum field theory techniques in momentum space. In particular, amplitude-based~\cite{Bjerrum-Bohr:2018xdl,Cheung:2018wkq,Kosower:2018adc,Cristofoli:2019neg,Bern:2019nnu,Bern:2019crd,Damgaard:2019lfh,Bjerrum-Bohr:2019kec,Damour:2019lcq,DiVecchia:2020ymx,Damour:2020tta,DiVecchia:2021ndb,DiVecchia:2021bdo,Herrmann:2021tct,Bjerrum-Bohr:2021vuf,Bjerrum-Bohr:2021din,Damgaard:2021ipf,Brandhuber:2021eyq,Bern:2021dqo,Bern:2021yeh,Bern:2020buy,Bern:2022kto,Damgaard:2022jem,Damgaard:2023ttc,DiVecchia:2023frv,Brunello:2025eso} and worldline-based~\cite{Goldberger:2004jt,Kalin:2019rwq,Kalin:2020mvi,Kalin:2020fhe,Mogull:2020sak,Jakobsen:2021smu,Mougiakakos:2021ckm,Riva:2021vnj,Dlapa:2021npj,Jakobsen:2022psy,Kalin:2022hph,Dlapa:2023hsl,Jakobsen:2023ndj,Damgaard:2023vnx,Driesse:2024xad} methods have advanced the two-body problem to fifth PM order~\cite{Driesse:2024xad}. Related methods have also reproduced known black-hole metrics perturbatively~\cite{Goldberger:2004jt,Duff:1973zz,Bjerrum-Bohr:2002fji,Neill:2013wsa,KoemansCollado:2018hss,Jakobsen:2020ksu,Mougiakakos:2020laz,Mougiakakos:2024nku}. These calculations include spinning solutions~\cite{Gambino:2024uge,Scheopner:2023rzp,Bianchi:2024shc,Sadu:2026wnn} and the Reissner--Nordstr\"om metric obtained from amplitudes of charged particles~\cite{Donoghue:2001qc,DOnofrio:2022cvn}.

Recently, an alternative formalism that solves the Einstein equation directly using quantum field theory was developed in Ref.~\cite{Damgaard:2024fqj}. It was first used to construct and sum the PM expansion of the Schwarzschild metric to all orders in $G$. The same approach has been applied to the Kerr metric~\cite{Damgaard:2026ocb}, the multipole expansion~\cite{Damgaard:2026kqg}, and two-body scattering~\cite{Cho:2023kux,Damgaard:2026whk}. The calculation uses Landau--Lifshitz (gothic) variables~\cite{Landau:1975} in harmonic gauge. For the black-hole solutions in this convention, the gothic metric takes a remarkably simple form. A further simplification comes from treating the gothic metric and its inverse as independent fields, with their inverse relation imposed as a constraint~\cite{Cheung:2017kzx,Gomez:2021shh}. Unlike conventional perturbative GR, in the doubled-metric prescription the field equations are of finite order in the fluctuations. After a Fourier transform, the perturbative equations define recursions in momentum space. Iterating the recursions generates loop-type integrals~\cite{Duff:1973zz}, and all the integrals required here can be evaluated as iterated one-loop bubble integrals~\cite{Damgaard:2024fqj,Damgaard:2026ocb}. One subtlety is that the Fourier transform is singular in certain cases. We thus apply dimensional regularization to the Fourier integrals, as for the loop integrals, following the prescription introduced in Ref.~\cite{Damgaard:2026ocb}.

In this Letter, we apply this recursive method to the Einstein--Maxwell system and construct the Reissner--Nordstr\"om (RN) metric~\cite{Reissner:1916,Nordstrom:1918} to all orders in $G$. The RN metric differs from the Schwarzschild and Kerr metrics in several ways. First, its source is not localized. For the Schwarzschild and Kerr cases, the sources are local and contribute only at first order. For the RN case, the electromagnetic field fills the entire space and enters the recursion at every order. Second, the Maxwell equation must be solved recursively along with the Einstein equations because the gauge potential modifies gravity. The recursion then couples the two fields, each acting as a source for the other, as in the two-body problem. Finally, the electric charge introduces another length scale and yields a double series expansion. The exact solution admits either horizons or a naked singularity, whereas the perturbative solution does not capture the global structure. The RN metric is therefore a natural setting for asking what determines the range of validity of the PM expansion~\cite{Christodoulou:1979,Damour:1990,Synge}.

The recursion approach treats the first two features directly. We derive and solve the recursions from the Einstein and Maxwell equations together iteratively, order by order in $G$. We obtain the metric and gauge potential to all orders in $G$ and restore the exact RN solution in harmonic coordinates. We then address the convergence radii. For the Schwarzschild metric the radius of convergence of the PM series coincides with the horizon~\cite{Damgaard:2024fqj}. For the RN metric, the same terms can be summed in two ways: the PM and $1/r$ expansions. We determine the radius of convergence exactly and find that it depends on how the terms of the series are organized. Summed in powers of $1/r$, the series converges down to the outer horizon for the sub-extremal case. We also consider the extremal and super-extremal cases. Summed order by order in $G$, the series converges only for $r^2>G^2M^2+GQ^2/4\pi$, outside the horizon. Borel summation extends both series to all $r>0$ and restores the exact metric.

%%%%%%%%%%%%%%%%%%%%%%%%%%%%%%%%%%%%%%%%%%%%%%%%%%
\textit{The metric in harmonic coordinates.}---We use the signature $(-,+,+,+)$, Heaviside--Lorentz units, and the two length scales $\rM=GM$ and $\rQ^2=GQ^2/4\pi$. As for Schwarzschild, harmonic coordinates are obtained from the shift $r=r_{\rm RN}-\rM$ of the standard radial coordinate $r_{\rm RN}$, and the line element is
\begin{equation}
\begin{aligned}
  \dd s^2={}&-\frac{r^2+\rv}{(r+\rM)^2}\dd t^2
  \\&
  +(r+\rM)^2\Big[\frac{\delta_{ij}}{r^2}-\frac{\rv\,x^ix^j}{r^4(r^2+\rv)}\Big]\dd x^i\dd x^j\,,
\end{aligned}
\label{eq:RNharmonic}
\end{equation}
where $\rv\equiv\rQ^2-\rM^2$\,. The corresponding gothic metric $\gf^{\mu\nu}=\sqrt{-g}\,g^{\mu\nu}=\eta^{\mu\nu}-\hf^{\mu\nu}$~\cite{Landau:1975} satisfying the harmonic condition $\partial_\mu\gf^{\mu\nu}=0$ is
\begin{equation}
\begin{gathered}
  \hf^{00}=\frac{(1+\frac{\rM}{r})^4}{1+\frac{\rv}{r^2}}-1\,,
  \quad
  \hf^{ij}=-\rv\,\frac{x^ix^j}{r^4}\,,
  \quad
  \mathfrak{h}^{0i} = 0\,,
\end{gathered}\label{eq:hclosed}
\end{equation}
with the gauge potential $A_0=\frac{Q}{4\pi(r+\rM)}\,.$ Expanding in $G$ at fixed $M$ and $Q$, a $G^{m+n}$ order term carries $\rM^m\rQ^{2n}$ and falls off as $r^{-m-2n}$, which gives the double series $\hf^{\mu\nu}=\sum\rM^m\rQ^{2n}\hf^{\mu\nu}|_{m,n}$ and $A_0=(Q/4\pi)\sum\rM^mA|_m$, with
\begin{equation}
\begin{gathered}
  \hf^{00}\big|_{m,n}=\frac{c_{m,n}}{r^{m+2n}}\,,
  \quad
  \hf^{ij}\big|_{0,1}{=}-\hf^{ij}\big|_{2,0}=-\frac{x^ix^j}{r^4}\,,
  \\
  c_{m,n}=(-1)^n\sum_{k}\binom{4}{m-2k}\binom{n+k}{k}\,,
    \quad
  A\big|_m=\frac{(-1)^m}{r^{m+1}}\,,
\end{gathered}\label{eq:general}
\end{equation}
where the sum runs over integers $k\ge0$ with $0\le m-2k\le4$, and $(m,n)\ne(0,0)$ for $\hf^{00}$. All other $\hf^{ij}|_{m,n}$ vanish. For $n=0$ one recovers the Schwarzschild value. For a sub-extremal black hole ($\rv<0$) the outer horizon in harmonic coordinates is at $r^2=-\rv$. 

%%%%%%%%%%%%%%%%%%%%%%%%%%%%%%%%%%%%%%%%%%%%%%%%%%
\textit{Field equations and recursions.}---Introducing the doubled field $\gft_{\mu\nu}=\eta_{\mu\nu}+\hft_{\mu\nu}$, subject to $\gf^{\mu\rho}\gft_{\rho\nu}=\delta^\mu{}_\nu$, the Einstein equations for static fields in harmonic gauge take the form
\begin{equation}
\Box\hf^\mu{}_\nu=\tau^\mu{}_\nu-\Tm^\mu{}_\nu-16\pi\rM\,v^\mu v_\nu\,\delta^3(\mathbf x)\,,
\label{eq:boxh}
\end{equation}
where $\Box=\nab$, $v^\mu=(1,0,0,0)$, $\hf^\mu{}_\nu=\hf^{\mu\rho}\eta_{\rho\nu}$, and $\mathcal{T}^{\mu}{}_{\nu}$ is the energy-momentum tensor density of the Maxwell field, given in Eq.~\eqref{eq:Tm} below. Following Ref.~\cite{Damgaard:2026ocb}, we organize the pseudo energy-momentum tensor density $\tau^\mu{}_\nu$ in two layers of auxiliary fields. The first layer fields are $A^{\mu\nu\rho}\equiv\gf^{\mu\kappa}\partial_\kappa\gf^{\nu\rho}$ and $ d_\mu \equiv -\tfrac14\gft_{\rho\sigma}\partial_\mu\gf^{\rho\sigma}$. The second-layer fields are built from the first-layer fields:
\begin{equation}
\begin{aligned}
  W^\mu{}_\nu
  &=2\partial_\kappa\big(A{}^{[\kappa\mu]}{}_{\nu} +\partial^{[\kappa}\hf^{\mu]}{}_{\nu}\big)+2\partial_\kappa\big(A^{[\kappa\mu]\lambda}\hft_{\lambda\nu}\big)\,,
  \\
  Z^\lambda{}_\kappa
  &=(2A^{\rho\lambda\sigma}-A^{\lambda\rho\sigma})\partial_\kappa\gft_{\rho\sigma}\,,
  \quad
  \calD^\lambda{}_\kappa=\gf^{\lambda\rho}d_\rho d_\kappa\,.
\end{aligned}\label{2nd_layer}
\end{equation}
Then $\tau^{\mu}{}_{\nu} =  W^\mu{}_\nu-\tfrac{1}{2}Z^\mu{}_\nu{+}\tfrac{1}{4}\delta^\mu{}_\nu Z^\kappa{}_\kappa+4\calD^\mu{}_\nu{-}2\delta^\mu{}_\nu\calD^\kappa{}_\kappa\,.$ For a static electric field $\mathcal{T}^{\mu}{}_{\nu}$ is given by
\begin{equation}
\begin{aligned}
  \Tm^0{}_0
  &=
  \frac{8\pi G}{\sqrt{-g}} \gf^{00}\gf^{ij}\partial_iA_0\partial_jA_0\,,
  \\
  \Tm^i{}_j
  &=
  \frac{16\pi G}{\sqrt{-g}} \gf^{00}\big[\gf^{ik}\partial_kA_0\partial_jA_0{-}\tfrac12\delta^i{}_j\gf^{kl}\partial_kA_0\partial_lA_0\big]\,.
\end{aligned}\label{eq:Tm}
\end{equation}
Next, the Maxwell equation $\partial_\mu(\sqrt{-g}F^{\mu\nu})=Qv^\nu\delta^3(\mathbf x)$ takes the form
\begin{equation}
\begin{gathered}
  \nab A_0=\partial_i\hat{\calE}^i-Q\delta^3(\mathbf x)\,,\quad
  \hat{\calE}^i\equiv\calE^i+\partial_iA_0\,,
  \\
  \calE^i\equiv\frac{\gf^{ij}\gf^{00}\partial_jA_0}{\sqrt{-g}}\,.
\end{gathered}
\label{eq:maxwell}
\end{equation}
%
%Below we write $A_0$, $\calE^i$ and $\hat{\calE}^i$ in units of $Q/4\pi$, so that $A_0$ becomes $A$. 
The point sources enter only at lowest PM order, since in dimensional regularization their products with the fields are scaleless and vanish~\cite{Damgaard:2026ocb}.

We now define the \emph{current} $\phi_{\bl}$ of a field $\phi$ as its $d$-dimensional Fourier transform, $\phi(\mathbf x)=\int_{\bl}e^{i\bl\cdot\mathbf x}\phi_{\bl}$ with $\int_{\bl}=\int\dd^d\ell/(2\pi)^d$ and $d=3-2\epsilon$. For instance, $\Jf^{\mu\nu}|^{m,n}_{\bl}$, $\Jft_{\mu\nu}|^{m,n}_{\bl}$ and $\calA|^{m,n}_{\bl}$ are the currents of $\hf^{\mu\nu}|_{m,n}$, $\hft_{\mu\nu}|_{m,n}$ and $A|_{m,n}$. Here we allow a double expansion of the gauge potential, $A=\sum\rM^m\rQ^{2n}A|_{m,n}$, and write $A|_m\equiv A|_{m,0}$ and $\calA|^m\equiv\calA|^{m,0}$. Then products of fields become convolutions, $[\phi_1*\phi_2]^{m,n}_{\bl}=\sum_{p,q}\int_{\bk}\phi_1|^{m-p,n-q}_{\bl-\bk}\,\phi_2|^{p,q}_{\bk}$, and derivatives become momentum insertions. We also define the Fourier transform of the field equations as \emph{recursions}, which become algebraic relations among currents. For example, the constraint and the first auxiliary field give the recursions
\begin{equation}
\begin{gathered}
  \Jft^{\mu\nu}\big|^{m,n}_{\bl}=\Jf^{\mu\nu}\big|^{m,n}_{\bl}+\big[\Jf^{\mu\kappa}*\Jft_\kappa{}^\nu\big]^{m,n}_{\bl}\,,
  \\
  A^{\mu\nu\rho}\big|^{m,n}_{\bl}=-i\ell^\mu\Jf^{\nu\rho}\big|^{m,n}_{\bl}+i\big[\Jf^{\mu\kappa}*k_\kappa\Jf^{\nu\rho}\big]^{m,n}_{\bl}\,,
\end{gathered}
\label{eq:rec}
\end{equation}
where $k_\kappa$ acts on the second factor. Each new current is thus a sum of iterated one-loop bubbles of lower-order currents. The basic bubble integral is
\begin{equation}
\begin{aligned}
  \int_{\bk}\frac{1}{|\bk|^{2\lambda_1}|\bl-\bk|^{2\lambda_2}}={}&\frac{\lv{d-2\lambda_1-2\lambda_2}}{(4\pi)^{d/2}}\,
  \frac{\Gm{\frac d2-\lambda_1}\Gm{\frac d2-\lambda_2}}{\Gamma(\lambda_1)\Gamma(\lambda_2)}\\
  &\times\frac{\Gm{\lambda_1+\lambda_2-\frac d2}}{\Gm{d-\lambda_1-\lambda_2}}\,,
\end{aligned}\label{eq:bubble}
\end{equation}
 For later convenience, we introduce the basis function
\begin{equation}
\begin{gathered}
  B^L_{n,j}(\bl)\equiv\mathcal{F}\Big[\frac{\rb^{2j}x^L}{r^n}\Big]\,,
  \qquad
  \rb^2=x^2+y^2+z^2\,,
  \\
  B_n=\Nn{n}\lv{n-d}\,,
  \quad \Nn{n}=\frac{2^{d-n}\pi^{d/2}\,\Gm{\frac{d-n}2}}{\Gm{\frac n2}}\,,
\end{gathered}\label{eq:Bdef}
\end{equation}
where $\mathcal{F}$ denotes the $d$-dimensional Fourier transform, and $L$ denotes a multi-index, $x^L=x^{i_{1}}x^{i_{2}}\cdots x^{i_{l}}$ $(i=1,2,3)$. We omit $L$ when it is empty and $j$ when $j=0$, so that $B_n=B_{n,0}$. Then all the nonvanishing currents corresponding to Eq. \eqref{eq:general} are
\begin{equation}
\begin{aligned}
  \mathfrak{J}^{00}\big|_{\bl}^{m, n}&=c_{m, n} B_{m+2 n}\,,
  \quad
  \mathfrak{J}^{i j}\big|_{\bl}^{2,0}{=} -\mathfrak{J}^{i j}\big|_{\bl}^{0,1} =B_{4}^{i j}\,,
  \\
  \mathcal{A}\big|_{\bl}^{m}&=(-1)^{m} B_{m+1}\,.
\end{aligned}\label{currents}
\end{equation}
The dimension $d=3-2\epsilon$ regularizes singular Fourier transforms, such as $\mathcal{F}[1/r^{2n+1}]$ for $n\in \mathbb{Z}_{+}$. Following the prescription of Ref.~\cite{Damgaard:2026ocb}, we first lift every expression to $d$-dimensional position space and derive the corresponding currents and recursions by the $d$-dimensional Fourier transform. Concretely, $r$ and $|\bl|$ are $d$-dimensional norms, the tensor indices of the field equations take the three values $x,y,z$, and the contraction $x_kx^k\equiv\bar{r}^2$ is kept distinct from $r^2$. Let us consider the following difference, $\frac{\delta r^{2}}{r^{n}} = \frac{r^{2}-\bar{r}^{2}}{r^{n}} \,.$ One would expect this difference to vanish as $\epsilon\to0$. However, for $n=3+2p$ with integer $p\ge1$, the Fourier transform of $\delta r^{2}/r^{n}$ retains a nonzero contribution in this limit, for three-dimensional $\bl$ ($\ell_k\ell^k=\lv2$): 
\begin{equation}
\begin{aligned}
  \mathcal{F}\left[\frac{\delta r^{2}}{r^{3+2p}}\right]_{\epsilon\to 0}
  =
  \frac{2^{3-p} \pi}{(p-1)!(2 p+1)!!}\left(-\lv{2}\right)^{p-1}\,, 
\end{aligned}\label{currents_for_RN}
\end{equation}
The inverse Fourier transform of this difference yields a nontrivial local term, which is proportional to a delta function at the origin and its derivatives
\begin{equation}
\begin{aligned}
  \mathcal{F}^{-1}\Big[\left(-\lv{2}\right)^{p-1}\Big]_{\epsilon\to 0}
  = 
  \left(\nabla^{2}\right)^{p-1} \delta^{3}(\mathbf{x})\,.
\end{aligned}\label{eq:deltar2FT}
\end{equation}
Note that the inverse Laplacian maps the right-hand side of Eq.~\eqref{eq:deltar2FT} to $-1/(4\pi r)$ for $p=1$, which is nonzero at $r>0$, and to a local term, $\left(\nabla^{2}\right)^{p-2}\delta^{3}(\mathbf{x})$, for $p\ge2$. Thus these terms can affect the solutions of the field equations. Our prescription avoids such a term, so they do not arise.

At each PM order we derive the recursions from the perturbative field equations and solve the recursion by evaluating the loop integrals iteratively. We then transform back to position space by restricting the results to $r=\rb$ to prevent the issue with $\delta r^{2}$ as in Eq.~\eqref{currents_for_RN},
\begin{equation}
\begin{gathered}
  \nabla^{2}\hf^\mu{}_\nu\big|_{m,n}=\mathcal{F}^{-1}\Big[\big(\tau^\mu{}_\nu-\Tm^\mu{}_\nu\big)\big|^{m,n}_{\bl}\Big]_{r=\rb}\,,
  \\
  \nabla^{2}A\big|_{m,n}=\mathcal{F}^{-1}\Big[i\ell_i \hat{\calE}^i\big|^{m,n}_{\bl}\Big]_{r=\rb}\,,
\end{gathered}\label{eq:Jrec}
\end{equation}
for all $(m,n)$ except the point-source seeds $\Jf^{00}|^{1,0}=4B_1$ and $\calA|^0=B_1$. Finally, we invert the three-dimensional Laplacian $\nabla^2 = \partial_{x}^{2}+ \partial_{y}^{2}+ \partial_{z}^{2}$, taking the solution that decays at infinity with no homogeneous solution added. 

The currents have poles at $\epsilon=0$. For example, $B_n$ has a pole for every odd $n\ge3$, and Eq.~\eqref{currents} contains such terms from order $G^2$ on. In dimensional regularization they are computed for arbitrary $\epsilon$. Applying the bubble integral formula, we derive the convolution formula among the basis functions
\begin{equation}
  B^L_{n_1,j_1}*B^{L'}_{n_2,j_2}=B^{LL'}_{n_1+n_2,\,j_1+j_2}\,.
\label{eq:R1}
\end{equation}
This formula plays a crucial role in the later discussions. Besides convolutions, we may consider other useful operations on the basis. A contraction between two indices of $x^L$ gives $x_kx^k=\rb^2$ and raises $j$ by one. A momentum insertion $i\ell_k$ is the transform of $\partial_k$,
\begin{equation}
  i\ell_k B^L_{n,j}=\sum_a\delta_k{}^{i_a}B^{L\setminus i_a}_{n,j}+2jB^{Lk}_{n,j-1}-n B^{Lk}_{n+2,j}\,,
\label{eq:Mrules}\end{equation}
where $Lk$ appends $k$ to $L$, and $L\setminus i_a$ removes $i_a$. Every current is therefore a sum of basis functions with rational coefficients that do not depend on $d$. Every source is therefore the exact transform of a function of $r$, $\rb^2$ and $x^i$ that does not depend on $\epsilon$. Its inverse transform in Eq.~\eqref{eq:Jrec} has no poles: they cancel between the transform and its inverse. The limit $\epsilon\to0$ is taken only after this step, as the restriction $r=\rb$, and no local term arises.

%Since $\partial_k(r^2-\rb^2)=0$, the restriction commutes with products and derivatives. The right-hand sides of Eq.~\eqref{eq:Jrec} are therefore the three-dimensional $\tau^\mu{}_\nu-\Tm^\mu{}_\nu$ and $\partial_iL^i$, evaluated on the lower-order fields. The recursion is thus, order by order, the Fourier transform of the iteration of the three-dimensional field equations. The harmonic RN metric solves these equations, and beyond first order its coefficients contain no homogeneous solution. Hence the recursion returns Eq.~\eqref{eq:general} at every order. Below we make this explicit, first at low orders and then to all orders.

%%%%%%%%%%%%%%%%%%%%%%%%%%%%%%%%%%%%%%%%%%%%%%%%%%
\textit{Low orders.}---
We now solve the recursion at first and second PM order in $d$-dimensional momentum space and derive 1PM and 2PM $\mathfrak{h}^{\mu\nu}$ and $A$. 
At first order the inputs are $\Jf^{00}|_{\bl}^{1,0}=4B_1$ and $\calA|_{\bl}^0=B_1$, with $i\ell_kB_1=-B^k_3$. The Maxwell term is a single bubble,
\begin{equation}
\begin{aligned}
  \Tm^0{}_0\big|_{\bl}^{0,1}&=-2\,B^k_3*B^k_3=-2B_{6,1}\,,
  \\
  \Tm^i{}_j\big|_{\bl}^{0,1}&=2\delta^i{}_jB_{6,1}-4B^{ij}_6\,.
\end{aligned}\label{eq:first}
\end{equation}
Since $\mathcal{F}^{-1}\big[B_{6,1}\big]_{r=\rb} = 1/r^{4}$, the sources $-\Tm^\mu{}_\nu|_{0,1}$ are $2/r^4$ and $-(2r^2\delta^i{}_j-4x^ix_j)/r^6$, and the inverse Laplacian gives $\hf^0{}_0|_{0,1}=1/r^2$, i.e.\ $\hf^{00}|_{0,1}=-1/r^2$, and $\hf^{ij}|_{0,1}=-x^ix^j/r^4$. The gauge potential follows in the same way. At $m=1$ the source is $i\ell_i \hat{\calE}^i$, with $\hat{\calE}^i|^{1,0}_{\bl}=-\big(\tfrac12\Jf^\kappa{}_\kappa|^{1,0}+\Jf^{00}|^{1,0}\big)*i\ell_iB_1=2B^i_4$. Then $i\ell_i \hat{\calE}^i|^{1,0}=6B_4-8B_{6,1}$ gives $-2/r^4=\nabla^{2}(-1/r^2)$, i.e.\ $A|_1=-1/r^2$. On the other hand, $\hat{\calE}^i|^{0,1}=-\frac12\mathcal{F}[x^i\delta r^2/r^7]$ vanishes at $r=\rb$, so $A$ does not depend on the charge.

At second order every source is a sum of one-loop bubbles of two first-order currents, and Eqs.~\eqref{eq:R1} and \eqref{eq:Mrules} turn each bubble into basis functions. It is straightforward to sum all bubbles, and the 00 components at 2PM order are
\begin{equation}
\begin{aligned}
  (\tau-\Tm)^0{}_0\big|_{\bl}^{2,0}&=48B_4-62B_{6,1}\,,
  \\
  (\tau-\Tm)^0{}_0\big|_{\bl}^{1,1}&=-36B_5+36B_{7,1}+24B_{9,2}\,,
  \\
  (\tau-\Tm)^0{}_0\big|_{\bl}^{0,2}&=6B_6-5B_{8,1}-7B_{10,2}-6B_{12,3} \,.
\end{aligned}\label{eq:second}
\end{equation}
Since $\mathcal{F}^{-1}\big[B_{p,j}\big]_{r=\rb}$ becomes $r^{2j-p}$, all terms of a given order have the same power. Thus the right-hand sides of Eq.~\eqref{eq:second} reduce to $-14/r^4$, $24/r^5$ and $-12/r^6$, which give $\hf^{00}|_{2,0}=7/r^2$, $\hf^{00}|_{1,1}=-4/r^3$ and $\hf^{00}|_{0,2}=1/r^4$ respectively, as in Eq.~\eqref{eq:general}. Note that at order $(1,1)$ the currents have their first pole. The current of $\hf^{00}|_{1,1}=-4/r^3$ is $-4B_3$, with
\begin{equation}
B_3=2^{1-2\epsilon}\pi^{1-\epsilon}\,\Gamma(-\epsilon)\,\lv{2\epsilon}=-\frac{2\pi}{\epsilon}+O(\epsilon^0)\,.
\label{eq:pole}\end{equation}
However, the pole is never expanded. When $B_3$ enters a bubble at the next order, the factor $1/\Gamma(-\epsilon)$ of Eq.~\eqref{eq:bubble} cancels it, e.g.\ $B_3*B_1=B_4$, and its exact inverse transform is simply $\mathcal{F}^{-1}[B_3]=1/r^3$. 

Similarly, evaluating the spatial components, we have
\begin{equation}
\begin{aligned}
  (\tau-\Tm)^i{}_j\big|^{2,0}_{\bl}&=2\delta^i{}_jB_{6,1}-4B^{ij}_6\,,
  \\
  (\tau-\Tm)^i{}_j\big|^{1,1}_{\bl}&= 8(B^{ij}_{9,1}-B^{ij}_7) -4\delta^i{}_j(B_{9,2}-B_{7,1}) \,,
  \\
  (\tau-\Tm)^i{}_j\big|^{0,2}_{\bl}&=-\delta^i{}_j(B_{8,1}-7B_{10,2}+6B_{12,3})
  \\
  &\quad+2(B^{ij}_8-7B^{ij}_{10,1}+6B^{ij}_{12,2})\,.
\end{aligned}\label{eq:11}
\end{equation}
Since $\mathcal{F}^{-1}\big[B^{ij}_{n,k}\big]_{r=\rb}=x^ix^jr^{2k-n}$, the three sources become $(2r^2\delta^i{}_j-4x^ix_j)/r^6$, $0$ and $0$. Applying the inverse Laplacian, we obtain $\hf^{ij}|_{2,0}=x^ix^j/r^4$, $\hf^{ij}|_{1,1}=0$ and $\hf^{ij}|_{0,2}=0$, as in Eq.~\eqref{eq:general}. With $\hf^{ij}|_{0,1}$, the spatial metric through second order is $-\rv\,x^ix^j/r^4$, already the closed form of Eq.~\eqref{eq:hclosed}. 

%%%%%%%%%%%%%%%%%%%%%%%%%%%%%%%%%%%%%%%%%%%%%%%%%%
\textit{All orders.}---We now show that the recursion returns Eq.~\eqref{eq:general} at every order. We sum each current over orders, $\Jf=\sum_{m,n}\rM^m\rQ^{2n}\Jf|^{m,n}$, as a formal power series and read off the order $(m,n)$ at the end. The currents of Eq.~\eqref{eq:general} are then built from three generating functions,
\begin{equation}
\begin{aligned}
  P_a&=\sum_{k\ge0}\binom ak\rM^kB_k\,,
  \quad
  \mathcal{F}^{-1}\big[P_{a}\big] = \Big(1+\frac{\rM}{r}\Big)^a \,,
  \\
  R_a&=\sum_{j\ge0}\binom aj\rv^{\,j}B_{2j}\,,
  \quad
  \mathcal{F}^{-1}\big[R_{a}\big] = \Big(1+\frac{\rv}{r^2}\Big)^a \,,
  \\
  S_a&=\sum_{j\ge0}\binom aj\rv^{\,j}B_{4j,j}\,,
  \quad
  \mathcal{F}^{-1}\big[S_{a}\big] = \Big(1+\frac{\rv \rb^2}{r^4}\Big)^a \,.
\end{aligned}\label{eq:PRS}
\end{equation}  
with real $a$. By Eq.~\eqref{eq:R1} they form groups under convolution, $P_a*P_b=P_{a+b}$ with unit $P_0=B_0=(2\pi)^d\delta^d(\bl)$, and likewise for $R_a$ and $S_a$.  By Eq.~\eqref{eq:Mrules} their momentum insertions are again convolutions, $i\ell_kP_a=-a\rM B^k_3*P_{a-1}$, $i\ell_kR_a=-2a\rv B^k_4*R_{a-1}$ and $i\ell_kS_a=2a\rv K^k*S_{a-1}$, with $K^k\equiv B^k_4-2B^k_{6,1}$. Then the currents are written by
\begin{equation}
\Jf^{00}=P_4*R_{-1}-B_0,\ \Jf^{ij}=-\rv B^{ij}_4,\ \calA=B_1*P_{-1}.
\label{eq:hypo}\end{equation}
Our main result is that these currents solve the recursion~\eqref{eq:Jrec} to all orders, exactly in $\epsilon$. We prove this by induction. Assume that Eq.~\eqref{eq:hypo} holds below order $(m,n)$. The induction step requires the source at a general order $(m,n)$, a sum over all ways of distributing $(m,n)$ among the factors. The generating functions perform this sum. Every auxiliary current is then a convolution of $P_a$, $R_b$, $S_c$ and a few basis functions, so its coefficient of $\rM^m\rQ^{2n}$ is an explicit finite sum for every $(m,n)$. Since $\tau$ is at least quadratic and $\Tm$ carries a factor $\rQ^2$, this coefficient involves only lower orders, and we may insert the complete sums. Each spatial contraction with $\Jf^{ij}$ adds a factor $-\rv B_{4,1}$, and these factors sum into $S_c$. For example,
\begin{equation}
\begin{gathered}
  \Jft_{ij}=-\rv B^{ij}_4*S_{-1}\,,\qquad
  \calE^i=R_{-\frac12}*S_{\frac12}*B^i_3\,,\\
  \Tm^0{}_0=-2\rQ^2\,P_{-2}*R_{-\frac12}*S_{\frac12}*B_{6,1}\,,
\end{gathered}\label{eq:allmom}
\end{equation}
All currents are listed in the Supplemental Material~\cite{SM}.

The last step is to collect the currents and map them to position space. 
In the time-time component, one can show that $\tau^0{}_0=W^0{}_0+\frac14Z^k{}_k-2\calD^k{}_k$ and $W^0{}_0=\Box\hf^0{}_0+\partial_k\mathcal V^k$ in position space, with $\mathcal V^k\equiv\gf^{kl}\gft_{00}\partial_l\gf^{00}$, and its current is $\ell_k\ell^k\Jf^{00}+i\ell_k\mathcal V^k$. Thus the time-time component reduces to
\begin{equation}
  \mathcal{F}^{-1}\big[(\tau-\Tm)^0{}_0\big]_{r=\rb}=\Box\hf^0{}_0+\partial_k\mathcal V^k+\tfrac14Z^k{}_k-2\calD^k{}_k-\Tm^0{}_0\,,
\label{eq:timesrc}
\end{equation}
where $\mathcal V^k$, $Z^k{}_k$ and $\calD^k{}_k$ at $r=\rb$ are given in~\cite{SM}, and the last four terms cancel by themselves. Its coefficient of $\rM^m\rQ^{2n}$ is therefore $\Box\hf^0{}_0|_{m,n}$.

In the spatial components, $\tau^{i}{}_{j}$ and $\mathcal{T}^{i}{}_{j}$ have the common tensor structure, $P^i{}_j\equiv\delta^i{}_j-2x^ix_j/r^2$. At $r=\rb$ they are $2\rM(\rM r^2-2\rv r-\rM\rv)P^i{}_j/(r^4(r+\rM)^2)$ and $2\rQ^2P^i{}_j/(r^2(r+\rM)^2)$ respectively, and their difference is
\begin{equation}
  \mathcal{F}^{-1}\big[\tau^i{}_j-\Tm^i{}_j\big]_{r=\rb}=-\frac{2\rv}{r^4}\,P^i{}_j=\Box\hf^i{}_j\,.
\label{eq:spatialeq}
\end{equation}
This source is linear in $\rv$ and contributes only at $(0,1)$ and $(2,0)$. Beyond these orders the gravitational self-interaction balances the electromagnetic stress, and $\hf^{ij}$ truncates.

For the Maxwell equation, $\mathcal{F}^{-1}[\calE^i]_{r=\rb}=x^i/r^3$ is divergence free at $r>0$, so that $\partial_i\hat{\calE}^i=\nab A$. Taking the coefficient of $\rM^m\rQ^{2n}$, the right-hand sides of Eq.~\eqref{eq:Jrec} are therefore $\Box\hf|_{m,n}$ and $\Box A|_{m,n}$ of the closed form, and the three-dimensional inverse Laplacian returns $\hf|_{m,n}$ and $A|_{m,n}$. This completes the induction. Thus the recursion gives the RN metric in harmonic gauge, Eq.~\eqref{eq:hclosed}, to all orders in $G$.

%%%%%%%%%%%%%%%%%%%%%%%%%%%%%%%%%%%%%%%%%%%%%%%%%%
\textit{Horizons and convergence.}---
We now address where the all-order series converges, and how this relates to the horizons. For Schwarzschild the PM series converges down to the horizon~\cite{Damgaard:2024fqj}. RN has two scales, $\rQ^2$ of order $G$ and $\rM^2$ of order $G^2$, and the same terms can be summed in two ways: order by order in $G$, as the recursion produces them, or in powers of $1/r$. We determine where each sum converges, compare with the horizons, and then apply Borel summation. We introduce the dimensionless variables $u=\rM/r$ and $v=\rQ^2/r^2$, so that $1+\hf^{00}=(1+u)^4/(1+v-u^2)$. The denominator vanishes at the horizons, $r^2=-\rv$. For sub-extremal charge, $\rQ<\rM$, the outer horizon is at $r_H\equiv(\rM^2-\rQ^2)^{1/2}$. For extremal charge it is at $r=0$, and for super-extremal charge there is no horizon and the metric is regular at all $r>0$.

The PM series is $1+\hf^{00}=\sum_NH_N$, where $H_N=\sum_{m+n=N}c_{m,n}u^mv^n$ collects the terms of order $G^N$, and satisfies $(1+v-u^2)\sum_{N}H_N = (1+u)^4$. We now use the ratio test. Comparing terms of order $G^N$ with $N\ge5$ gives
\begin{equation}
  H_N=-v\,H_{N-1}+u^2H_{N-2}\,.
\label{eq:Hrec}\end{equation}
Dividing by $H_{N-1}$, the ratio $\rho_N\equiv H_N/H_{N-1}$ obeys $\rho_N=-v+u^2/\rho_{N-1}$. If $\rho_N\to\lambda$ as $N\to\infty$, we have $\lambda=-v+u^2/\lambda$, i.e.,
\begin{equation}
  \lambda^2+v\lambda-u^2=0\,,\qquad
  \lambda_\pm=\tfrac12\Big(\!-v\pm\sqrt{v^2+4u^2}\Big)\,.
\label{eq:lambda}\end{equation}
The $N\to \infty$ limit is $\lambda_-$, as we now show. Since Eq.~\eqref{eq:Hrec} is a linear recursion with constant coefficients, the solution of the recursion is given by  
\begin{equation}
  H_N=a_+\lambda_+^N+a_-\lambda_-^N\,, \qquad N\geq3\,,
\label{eq:Hsol}\end{equation}
and $a_\pm$ are fixed by the first terms. Since $|\lambda_-|=\lambda_++v>\lambda_+$ for $Q\neq0$, the ratio $\frac{H_{N}}{H_{N-1}}=\lambda_{-} \frac{a_{-}+a_{+}x^{N}}{a_{-}+a_{+}x^{N-1}}$, where $x\equiv \frac{\lambda_{+}}{\lambda_{-}}$, tends to $\lambda_-$ as $N\to\infty$. By the ratio test the series converges for $|\lambda_-|<1$, i.e.\ $u^2+v<1$, or
\begin{equation}
  r^2>r_{c}^{2}\equiv \rM^2+\rQ^2\,.
\label{eq:PMradius}\end{equation}
The radius $r_c$ lies outside the outer horizon $r_H$. In the shell $r_H<r<r_c$ the metric is regular, but the PM series diverges. The two radii agree only for $Q=0$, which is the Schwarzschild series that converges for $r>\rM$~\cite{Damgaard:2024fqj}. The same radius holds for extremal and super-extremal charge, where the metric is regular at all $r>0$. For extremal charge, $v=u^2$ and $r_c=\sqrt2\,\rM$. The sum of the series is the polynomial $(1+\rM/r)^4$, but every $H_N$ with $N\ge5$ is nonzero, and the PM series diverges for $r<\sqrt2\,\rM$. For super-extremal charge there is no horizon, yet the PM series still diverges for $r<r_c$, with $r_c^2=\rv+2\rM^2$. 

We may reorganize the series expansion in powers of $1/r$ rather than Newton's constant. Let $1+\hf^{00}=\sum_N T_N$ with $T_{N} \propto r^{-N}$. In this grouping $v-u^2=\rv/r^2$ is a single term. Multiplying the series by $1+\rv/r^2$ gives $(1+\rM/r)^4$, which has no terms beyond $r^{-4}$, so that
\begin{equation}
  T_N=-\frac{\rv}{r^2}\,T_{N-2}\,,\qquad N\ge5\,,
\label{eq:Trec}\end{equation}
and the solution takes the form
\begin{equation}
  T_N=b_+\mu_+^N+b_-\mu_-^N\,,
  \quad
  N\geq3\,,
  \quad 
  \rv\neq0 \,,
\label{eq:Tsol}\end{equation}
where $\mu_\pm=\pm(-\rv)^{1/2}/r$ and $b_\pm$ are fixed by the first terms~\cite{SM}. The ratio of terms two steps apart is constant, $|T_N/T_{N-2}|=|\rv|/r^2$. The ratio test shows that the series converges if and only if $r^2>|\rv|$. For sub-extremal charge it converges down to the horizon. For extremal charge the $1/r$ series terminates and needs no Borel summation. For super-extremal charge it converges for $r>\sqrt\rv$, limited by the complex poles $r=\pm i\sqrt\rv$. The PM and $1/r$ series are two different expansions of the same function, Eq.~\eqref{eq:hclosed}, and have different radii of convergence. In the shell $r_H<r<r_c$ the two expansions therefore behave differently. The metric is regular there, and the $1/r$ series converges to it, while the PM series diverges. 

Both series can be Borel summed. Borel summation of the PM expansion has recently been studied for a high-energy limit of two-body scattering, where the series is asymptotic~\cite{Damgaard:2026zqj}. Here, beyond the first terms, both are sums of geometric sequences, as in Eqs.~\eqref{eq:Hsol} and \eqref{eq:Tsol}. Their Borel transforms, as functions of the Borel variable $t$, are exponentials,
\begin{equation}
\begin{gathered}
  \sum_N\frac{H_N}{N!}\,t^N=p_H(t)+a_+e^{\lambda_+t}+a_-e^{\lambda_-t}\,,\\
  \sum_N\frac{T_N}{N!}\,t^N=p_T(t)+b_+e^{\mu_+t}+b_-e^{\mu_-t}\,,
\end{gathered}\label{eq:Borel}
\end{equation}
where $p_H$ and $p_T$ are polynomials of second degree~\cite{SM}. The Borel transforms are entire functions of $t$ for every $r$, and the Laplace integral gives $\int_0^\infty\dd t\,e^{-t}e^{\lambda t}=1/(1-\lambda)$ for each exponential. The Borel sums are therefore the first terms plus $a_\pm/(1-\lambda_\pm)$, or plus $b_\pm/(1-\mu_\pm)$. The alternating root $\lambda_-<0$ no longer limits the sum. Both Borel sums are rational functions of $r$, and both are equal to $1+\hf^{00}$ of Eq.~\eqref{eq:hclosed}~\cite{SM}. Their only singularity is the pole at the horizon, where $\lambda_+=\mu_+=1$. For extremal and super-extremal charge the Laplace integrals converge at all $r>0$. For sub-extremal charge they converge outside the horizon, and the rational result continues them through the pole to all $r>0$. Borel summation thus extends both expansions inside the horizon, down to $r\to0$, for every value of the charge, and all of them give the same function.

The PM sum defines $1+\hf^{00}$ only for $r>r_c$. The $1/r$ series converges on a larger region and agrees with the PM sum for $r>r_c$, so it is the analytic continuation of the PM sum in $r$, down to the outer horizon. The Borel sums continue both series further, to all $r>0$. The only singularity on the way is the horizon pole. Thus the radius $r_c$ is a property of the PM expansion, not of the geometry.

%%%%%%%%%%%%%%%%%%%%%%%%%%%%%%%%%%%%%%%%%%%%%%%%%%
\textit{Conclusion.}---We have constructed the RN metric to all orders in $G$ from a momentum-space recursion, with dimensional regularization. The electromagnetic field acts as an extended, metric-dependent source at every order, and the Maxwell equation is solved together with the Einstein equations. With the prescription of Eq.~\eqref{eq:Jrec}, the recursion is exactly the Fourier transform of the perturbative Einstein and Maxwell equations. Dimensional regularization defines the singular intermediate transforms and loop integrals, their poles cancel in the exact inverse transform, and nothing of the regulator remains in the metric. Defining the generating functions $P_a$, $R_a$ and $S_a$, the closed-form currents solve the recursion to all orders, exactly in $\epsilon$. Summed order by order in $G$, the series converges for $r^2>G^2M^2+GQ^2/4\pi$, outside the outer horizon. Summed in powers of $1/r$, it converges down to the outer horizon for sub-extremal charge. The $1/r$ series is the analytic continuation of the PM sum, so the PM radius is a property of the expansion rather than of the geometry. Borel summation extends both series to all $r>0$, for every value of the charge, and both give the exact metric. Several simplifications in our calculation are specific to harmonic gauge: the time-time component of the doubled field truncates in the charge, and the auxiliary fields $Z$ and $\calD$ are linear in $\rv$ at $r=\rb$~\cite{SM}.

A natural next step is the Kerr--Newman metric, which combines the spin expansion of Ref.~\cite{Damgaard:2026ocb} with the present charge expansion. Its harmonic form is no longer rational, and the residual gauge freedom of harmonic coordinates should play a role, as it does for Kerr~\cite{Damgaard:2026ocb}. Dyonic and dilatonic black holes, in which additional fields enter the recursion, are further examples, as are charged black holes in higher dimensions, since the recursions are available in any dimension~\cite{Damgaard:2026ocb} and the gothic form of the Maxwell stress carries over unchanged. More generally, the structure found here, two coupled fields with one acting as a source for the other, is shared by the gravitational two-body problem, and we expect the control of dimensionally regularized Fourier transforms developed here to be useful there as well.
\\

%%%%%%%%%%%%%%%%%%%%%%%%%%%%%%%%%%%%%%%%%%%%%%%%%%
%   Acknowledgments
%%%%%%%%%%%%%%%%%%%%%%%%%%%%%%%%%%%%%%%%%%%%%%%%%%
\begin{acknowledgments}
We are grateful to Poul H. Damgaard for suggesting this problem, for
collaboration in the early stages of this work, and for many helpful
discussions. The work of KL is supported by the National Research Foundation of Korea (NRF) grant funded by the Korea government (MSIT) RS-2025-24533223 and KIAS Individual Grant QP106001.
\end{acknowledgments}

%%%%%%%%%%%%%%%%%%%%%%%%%%%%%%%%%%%%%%%%%%%%%%%%%%
%   Reference
%%%%%%%%%%%%%%%%%%%%%%%%%%%%%%%%%%%%%%%%%%%%%%%%%%

\bibliography{RN_recursion_arxiv_v1}

%%%%%%%%%%%%%%%%%%%%%%%%%%%%%%%%%%%%%%%%%%%%%%%%%%
%   Supplemental Material
%%%%%%%%%%%%%%%%%%%%%%%%%%%%%%%%%%%%%%%%%%%%%%%%%%
%TC:ignore
\clearpage
\onecolumngrid
\setcounter{equation}{0}
\setcounter{table}{0}
\renewcommand{\theequation}{S\arabic{equation}}
\renewcommand{\thetable}{S\arabic{table}}
\begin{center}
{\large\bfseries Supplemental Material}
\end{center}

In the all-order part of the main text the currents are written as convolutions of the generating functions $P_a$, $R_a$, $S_a$ and of a few basis functions. Here we evaluate these convolutions explicitly, both in momentum space and in position space. Each convolution is a one-loop bubble of basis functions, and by the convolution theorem, \Mref{eq:R1}, its value is again a basis function. The loop integrals can therefore be carried out as products in lifted position space, and every current is the exact transform of a closed-form function. Below we give the basis functions in momentum space, explain why loops are products, list all currents in closed form, give their values at $r=\rb$, and list the coefficients at low orders. Finally, we give the Borel sums of the two expansions of $1+\hf^{00}$ discussed in the main text.

\section{Basis functions and convolution}
\label{sec:basis}

We use the conventions of the main text. The radius $r$ and the momentum $|\bl|$ are $d$-dimensional norms, $d=3-2\epsilon$, while the tensor indices take the three values $x,y,z$. The contractions $\rb^2\equiv x_kx^k$ and $\bar\ell^2\equiv\ell_k\ell^k$ are kept distinct from $r^2$ and $\lv2$. The basis functions are
\begin{equation}
B^L_{n,j}=\mathcal{F}\Big[\frac{\rb^{2j}x^L}{r^n}\Big]=(i\partial_{\bl})^L\,\big(-\partial_{\ell_k}\partial_{\ell_k}\big)^j\,B_n\,,\qquad
B_n=\Nn n\lv{n-d}\,,\qquad
\Nn n=\frac{2^{d-n}\pi^{d/2}\,\Gamma\big(\frac{d-n}2\big)}{\Gamma\big(\frac n2\big)}\,,
\label{eq:Bmom}
\end{equation}
where $(i\partial_{\bl})^L=i\partial_{\ell_{i_1}}\cdots i\partial_{\ell_{i_k}}$ and only $\partial_{\ell_k}\lv{}=\ell_k/\lv{}$ with $k=x,y,z$ is used. With $p_n\equiv n-d$, the functions needed below are
\begin{equation}
\begin{aligned}
B^i_n&=i\,\Nn n\,p_n\,\ell^i\lv{p_n-2}\,,\\
B^{ij}_n&=-\Nn n\,p_n\Big[\delta^{ij}\lv{p_n-2}+(p_n-2)\,\ell^i\ell^j\lv{p_n-4}\Big]\,,\\
B_{n,1}&=-\Nn n\,p_n\Big[3\lv{p_n-2}+(p_n-2)\,\bar\ell^2\lv{p_n-4}\Big]\,,\\
B^i_{n,1}&=-i\,\Nn n\,p_n(p_n-2)\,\ell^i\Big[5\lv{p_n-4}+(p_n-4)\,\bar\ell^2\lv{p_n-6}\Big]\,.
\end{aligned}
\label{eq:Bexpl}
\end{equation}
Higher tensors and higher $j$ follow by further derivatives. All Gamma functions are kept exact. For odd $n\ge3$, $\Nn n$ has a pole at $\epsilon=0$, but the products $\Nn n\,p_n$ that appear in the tensor functions can be finite. For example, $\Nn3\,p_3=-2^{2-2\epsilon}\pi^{1-\epsilon}\Gamma(1-\epsilon)\to-4\pi$, so that $B^i_3\to-4\pi i\,\ell^i/\lv2$, the transform of $x^i/r^3$ in three dimensions.

A convolution of two basis functions is the one-loop bubble of \Mref{eq:bubble}. By \Mref{eq:R1} its value is
\begin{equation}
B^L_{n_1,j_1}*B^{L'}_{n_2,j_2}=B^{LL'}_{n_1+n_2,\,j_1+j_2}\,,
\label{eq:conv}
\end{equation}
an identity between meromorphic functions of $d$. In position space this is the product $\rb^{2j_1}x^Lr^{-n_1}\cdot\rb^{2j_2}x^{L'}r^{-n_2}$. A momentum insertion $i\ell_k$ is the transform of $\partial_k$, evaluated with $\partial_kr=x_k/r$ and $\partial_kx^l=\delta_k{}^l$, and an index contraction is $x_kx^k=\rb^2$. Hence, for any two currents that are transforms of lifted functions,
\begin{equation}
\mathcal{F}[f]*\mathcal{F}[g]=\mathcal{F}[fg]\,,\qquad i\ell_k\mathcal{F}[f]=\mathcal{F}[\partial_kf]\,,
\label{eq:hom}
\end{equation}
exactly in $\epsilon$. Every loop of the recursion can thus be evaluated by multiplying and differentiating lifted functions of $r$, $\rb^2$ and $x^i$, and transforming the result with Eq.~\eqref{eq:Bmom}. The last step of the prescription, \Mref{eq:Jrec}, sets $r=\rb$ in these functions, with $\mathcal{F}^{-1}[B^L_{n,j}]|_{r=\rb}=x^Lr^{2j-n}$.

\section{Generating functions}
\label{sec:gen}

Each current is summed over orders as a formal power series, $\Jf=\sum_{m,n}\rM^m\rQ^{2n}\Jf|^{m,n}$, and likewise for all auxiliary currents. With $\rv=\rQ^2-\rM^2$ we define the lifted functions
\begin{equation}
p=1+\frac{\rM}{r}\,,\qquad q=1+\frac{\rv}{r^2}\,,\qquad s=1+\frac{\rv\,\rb^2}{r^4}\,.
\label{eq:pqs}
\end{equation}
The generating functions of \Mref{eq:PRS} are their powers,
\begin{equation}
\begin{aligned}
P_a&=\sum_{k\ge0}\binom ak\rM^kB_k=\mathcal{F}[p^a]\,,\qquad
R_a=\sum_{j\ge0}\binom aj\rv^{\,j}B_{2j}=\mathcal{F}[q^a]\,,\qquad
S_a=\sum_{j\ge0}\binom aj\rv^{\,j}B_{4j,j}=\mathcal{F}[s^a]\,,
\end{aligned}
\label{eq:PRSpos}
\end{equation}
with $\binom ak=a(a-1)\cdots(a-k+1)/k!$ for any real $a$. For $a\notin\mathbb N$ the sums do not terminate, but each coefficient of $\rM^m\rQ^{2n}$ is a finite sum of basis functions. By Eq.~\eqref{eq:hom}, $P_a*P_b=P_{a+b}$ is $p^ap^b=p^{a+b}$, and likewise for $R_a$ and $S_a$. The momentum insertions are
\begin{equation}
i\ell_kP_a=-a\rM B^k_3*P_{a-1}\,,\qquad
i\ell_kR_a=-2a\rv B^k_4*R_{a-1}\,,\qquad
i\ell_kS_a=2a\rv K^k*S_{a-1}\,,
\label{eq:ins}
\end{equation}
with
\begin{equation}
K^k=B^k_4-2B^k_{6,1}=\mathcal{F}\Big[\frac{x^k(r^2-2\rb^2)}{r^6}\Big]\,.
\label{eq:K}
\end{equation}
The functions $R_a$ and $S_a$ differ for $d\ne3$, since $q\ne s$ for $r\ne\rb$, but both become $(1+\rv/r^2)^a$ at $r=\rb$.

\section{All currents in closed form}
\label{sec:closed}

Inserting the currents of \Mref{eq:hypo} into the recursion and evaluating every loop with Eq.~\eqref{eq:conv} gives the following results. Each current is given in three forms: the convolution of the main text, its value in momentum space as a series of basis functions, and the lifted position-space function whose transform it is. The momentum-space series are explicit functions of $\bl$ through Eqs.~\eqref{eq:Bmom} and \eqref{eq:Bexpl}. All summation indices $k,u,v$ run over the non-negative integers, $\binom ak$ is the generalized binomial coefficient, and we use
\begin{equation}
G_{a,b,c}\equiv P_a*R_b*S_c=\sum_{k,u,v}\binom ak\binom bu\binom cv\,\rM^k\rv^{\,u+v}\,B_{k+2u+4v,\,v}=\mathcal{F}\big[p^aq^bs^c\big]\,.
\label{eq:G}
\end{equation}
The fields $\calE^i$ and $\hat\calE^i$ are defined in \Mref{eq:maxwell}, and the gauge potential and $\calE^i$ are in units of $Q/4\pi$. All components that are not listed vanish; in particular $d_0=0$, $Z^0{}_0=\calD^0{}_0=0$, and $W^i{}_j=W^0{}_i=W^i{}_0=0$.

\paragraph{Metric and gauge potential.}
\begin{equation}
\begin{aligned}
\Jf^{00}&=P_4*R_{-1}-B_0={\sum_{k,u}}'\binom4k(-1)^u\rM^k\rv^{\,u}B_{k+2u}=\mathcal{F}\Big[\frac{p^4}{q}-1\Big]\,,\\
\Jf^{ij}&=-\rv B^{ij}_4=\mathcal{F}\Big[-\frac{\rv\,x^ix^j}{r^4}\Big]\,,\\
\calA&=B_1*P_{-1}=\sum_k(-\rM)^kB_{k+1}=\mathcal{F}\Big[\frac1{r+\rM}\Big]\,,
\end{aligned}
\label{eq:S-hypo}
\end{equation}
where the prime excludes $k=u=0$.

\paragraph{Doubled field and determinant.}
\begin{equation}
\begin{aligned}
\Jft_{00}&=B_0-P_{-4}*R_1=-{\sum_{k}}'\sum_{u=0}^1\binom{-4}k\rM^k\rv^{\,u}B_{k+2u}=\mathcal{F}\Big[1-\frac q{p^4}\Big]\,,\\
\Jft_{ij}&=-\rv B^{ij}_4*S_{-1}=-\sum_v(-1)^v\rv^{\,v+1}B^{ij}_{4v+4,\,v}=\mathcal{F}\Big[-\frac{\rv\,x_ix_j}{r^4+\rv\rb^2}\Big]\,,\\
\det(\delta^{ij}-\Jf^{ij})&=S_1=B_0+\rv B_{4,1}=\mathcal{F}[s]\,,\\
-g&\to G_{4,-1,1}=\mathcal{F}\Big[\frac{p^4s}{q}\Big]\,,\qquad
\frac1{\sqrt{-g}}\to G_{-2,\frac12,-\frac12}=\mathcal{F}\Big[\frac1{p^2}\Big(\frac qs\Big)^{1/2}\Big]\,,
\end{aligned}
\label{eq:S-det}
\end{equation}
where the arrow denotes the full transform, including the flat part, and the prime in $\Jft_{00}$ excludes $k=u=0$.

\paragraph{First layer.}
The function $\Lambda^i$ is a single series of vector basis functions,
\begin{equation}
\Lambda^i\equiv P_{-4}*R_1*i\ell_i\Jf^{00}=-4\rM B^i_3*P_{-1}+2\rv B^i_4*R_{-1}
=\sum_{n\ge3}\lambda_n\,B^i_n=\mathcal{F}\Big[-\frac{4\rM x^i}{r^2(r+\rM)}+\frac{2\rv\,x^i}{r^2(r^2+\rv)}\Big]\,,
\label{eq:S-Lambda}
\end{equation}
with $\lambda_n=4(-\rM)^{n-2}-2(-\rv)^{n/2-1}$ for even $n$ and $\lambda_n=4(-\rM)^{n-2}$ for odd $n$. In position space it is $\partial_i\ln(p^4/q)$, and $\partial_i\hf^{00}=(p^4/q)\Lambda_i$. The other first-layer fields are
\begin{equation}
\begin{aligned}
d_i&=-\tfrac14\big(\Lambda^i+2\rv K^i*S_{-1}\big)
=-\tfrac14\Lambda^i-\tfrac12\sum_v(-1)^v\rv^{\,v+1}\big(B^i_{4v+4,\,v}-2B^i_{4v+6,\,v+1}\big)
=\mathcal{F}\Big[-\frac14\,\partial_i\ln\frac{p^4s}{q}\Big]\,,\\
A^{i00}&=-S_1*i\ell_i\Jf^{00}=\sum_{k,u}N\binom4k(-1)^u\rM^k\rv^{\,u}\big(B^i_{N+2}+\rv B^i_{N+6,1}\big)=\mathcal{F}\big[-s\,\partial_i\hf^{00}\big]\,,\\
\overline A^{i00}&=-\rv B_{4,1}*i\ell_i\Jf^{00}=\sum_{k,u}N\binom4k(-1)^u\rM^k\rv^{\,u+1}B^i_{N+6,1}=\mathcal{F}\big[-(s-1)\,\partial_i\hf^{00}\big]\,,\\
\overline A^{ijk}&=2\rv^2B^{ij}_4*K^k=2\rv^2\big(B^{ijk}_8-2B^{ijk}_{10,1}\big)=\mathcal{F}\Big[\frac{2\rv^2x^ix^jx^k(r^2-2\rb^2)}{r^{10}}\Big]\,,\\
A^{ijk}&=\rv\big(\delta^{ij}B^k_4+\delta^{ik}B^j_4-4B^{ijk}_6\big)+\overline A^{ijk}
=\mathcal{F}\Big[\frac{\rv(\delta^{ij}x^k+\delta^{ik}x^j)}{r^4}-\frac{4\rv\,x^ix^jx^k}{r^6}\Big]+\overline A^{ijk}\,,
\end{aligned}
\label{eq:S-first}
\end{equation}
with $N\equiv k+2u$. We write $d^i=\sum_{n,a}\delta_{n,a}B^i_{n,a}$, with the coefficients $\delta_{n,a}$ read off from the first line.

\paragraph{Second layer.}
For the divergences we use $\ell_k\ell^kB_n=n\big(3B_{n+2}-(n+2)B_{n+4,1}\big)$ and $i\ell_iB^i_{n,a}=(3+2a)B_{n,a}-nB_{n+2,a+1}$, both from \Mref{eq:Mrules}. Then
\begin{equation}
\begin{aligned}
\calV^i&=S_1*\Lambda^i=\sum_{n\ge3}\lambda_n\big(B^i_n+\rv B^i_{n+4,1}\big)=\mathcal{F}\big[s\,\Lambda_i\big]\,,\\
W^0{}_0&=\ell_k\ell^k\Jf^{00}+i\ell_i\calV^i
={\sum_{k,u}}'N\binom4k(-1)^u\rM^k\rv^{\,u}\big(3B_{N+2}-(N+2)B_{N+4,1}\big)\\
&\quad+\sum_{n\ge3}\lambda_n\big(3B_n-nB_{n+2,1}+5\rv B_{n+4,1}-(n+4)\rv B_{n+6,2}\big)
=\mathcal{F}\big[-\partial_k\partial_k\hf^{00}+\partial_k(s\Lambda_k)\big]\,,\\
Z^i{}_j&=S_1*\Lambda^i*\Lambda_j-4\rv^2S_{-1}*K^i*K_j\\
&=\sum_{n,n'\ge3}\lambda_n\lambda_{n'}\big(B^{ij}_{n+n'}+\rv B^{ij}_{n+n'+4,1}\big)
-4\sum_v(-1)^v\rv^{\,v+2}\big(B^{ij}_{4v+8,\,v}-4B^{ij}_{4v+10,\,v+1}+4B^{ij}_{4v+12,\,v+2}\big)\\
&=\mathcal{F}\Big[s\,\Lambda_i\Lambda_j-\frac{4\rv^2x_ix_j(r^2-2\rb^2)^2}{r^{12}\,s}\Big]\,,\\
\calD^i{}_j&=S_1*d^i*d_j=\sum_{n,a,n',b}\delta_{n,a}\delta_{n',b}\big(B^{ij}_{n+n',\,a+b}+\rv B^{ij}_{n+n'+4,\,a+b+1}\big)=\mathcal{F}\big[s\,d_id_j\big]\,.
\end{aligned}
\label{eq:S-second}
\end{equation}
Inside $\mathcal{F}[\cdots]$, $\Lambda_i$ and $d_i$ stand for the lifted functions of Eqs.~\eqref{eq:S-Lambda} and \eqref{eq:S-first}.

\paragraph{Maxwell terms.}
With $i\ell_k\calA=-B^k_3*P_{-2}=\mathcal{F}[-x_k/(r(r+\rM)^2)]$, $\Sigma\equiv G_{-2,-\frac12,\frac12}=\mathcal{F}[p^{-2}(s/q)^{1/2}]$ and $N_v\equiv k+2u+4v$,
\begin{equation}
\begin{aligned}
\calE^i&=R_{-\frac12}*S_{\frac12}*B^i_3=\sum_{u,v}\binom{-\frac12}u\binom{\frac12}v\rv^{\,u+v}B^i_{2u+4v+3,\,v}=\mathcal{F}\Big[\Big(\frac sq\Big)^{1/2}\frac{x^i}{r^3}\Big]\,,\\
\Tm^0{}_0&=-2\rQ^2\,\Sigma*B_{6,1}=-2\rQ^2\sum_{k,u,v}\binom{-2}k\binom{-\frac12}u\binom{\frac12}v\rM^k\rv^{\,u+v}B_{N_v+6,\,v+1}
=\mathcal{F}\Big[-\frac{2\rQ^2}{p^2}\Big(\frac sq\Big)^{1/2}\frac{\rb^2}{r^6}\Big]\,,\\
\Tm^i{}_j&=-4\rQ^2\,\Sigma*\big(B^{ij}_6-\tfrac12\delta^i{}_jB_{6,1}\big)
=-4\rQ^2\sum_{k,u,v}\binom{-2}k\binom{-\frac12}u\binom{\frac12}v\rM^k\rv^{\,u+v}\big(B^{ij}_{N_v+6,\,v}-\tfrac12\delta^i{}_jB_{N_v+6,\,v+1}\big)\\
&=\mathcal{F}\Big[-\frac{4\rQ^2}{p^2}\Big(\frac sq\Big)^{1/2}\frac{x^ix_j-\frac12\delta^i{}_j\rb^2}{r^6}\Big]\,.
\end{aligned}
\label{eq:S-maxwell}
\end{equation}
The pseudo-tensor follows from the expression for $\tau^\mu{}_\nu$ below \Mref{2nd_layer}. We have derived every position-space function independently from the definitions of the fields in the main text, Eqs.~(\ref{2nd_layer})--(\ref{eq:maxwell}) and the definitions of the first-layer fields above them, by computing in lifted position space with explicit components $x,y,z$ and a separate variable $r$. They agree with the convolutions in every component, and the momentum-space series agree with their expansions through fifth order in $\rM$ and $\rv$.

\section{Values at $r=\rb$}
\label{sec:3d}

At $r=\rb$ one has $s=q$, and by $\mathcal{F}^{-1}[B^L_{n,j}]_{r=\rb}=x^Lr^{2j-n}$ the currents become the three-dimensional closed forms. Defining $X\equiv2\rM r^2-\rv(r-\rM)$ and $P^i{}_j\equiv\delta^i{}_j-2x^ix_j/r^2$, we have
\begin{equation}
\begin{gathered}
\Jft_{ij}\to-\frac{\rv\,x_ix_j}{r^2(r^2+\rv)}\,,\qquad
\frac1{\sqrt{-g}}\to\frac{r^2}{(r+\rM)^2}\,,\qquad
\Lambda_i\to\partial_i\ln\frac{(r+\rM)^4}{r^2(r^2+\rv)}\,,\qquad
d_i\to\frac{\rM x_i}{r^2(r+\rM)}\,,\qquad
K^i\to-\frac{x^i}{r^4}\,,\\
A^{i00}\to\frac{2(r+\rM)^3X\,x^i}{r^6(r^2+\rv)}\,,\qquad
\overline A^{i00}\to\frac{2\rv(r+\rM)^3X\,x^i}{r^6(r^2+\rv)^2}\,,\qquad
\overline A^{ijk}\to-\frac{2\rv^2x^ix^jx^k}{r^8}\,,\\
A^{ijk}\to\frac{\rv(\delta^{ij}x^k+\delta^{ik}x^j)}{r^4}-\frac{2\rv(2r^2+\rv)x^ix^jx^k}{r^8}\,,\\
\calV^k\to-\frac{2X\,x^k}{r^4(r+\rM)}\,,\qquad
Z^i{}_j\to\frac{16\rM(\rM r-\rv)\,x^ix_j}{r^5(r+\rM)^2}\,,\qquad
\calD^i{}_j\to\frac{\rM^2(r^2+\rv)\,x^ix_j}{r^6(r+\rM)^2}\,,\\
\calE^i\to\frac{x^i}{r^3}\,,\qquad
\Tm^0{}_0\to-\frac{2\rQ^2}{r^2(r+\rM)^2}\,,\qquad
\Tm^i{}_j\to\frac{2\rQ^2\,P^i{}_j}{r^2(r+\rM)^2}\,,\\
\tau^i{}_j\to\frac{2\rM(\rM r^2-2\rv r-\rM\rv)\,P^i{}_j}{r^4(r+\rM)^2}\,,
\end{gathered}
\label{eq:S-3d}
\end{equation}
where the arrow denotes $\mathcal{F}^{-1}[\cdots]_{r=\rb}$. These are the inputs of Eqs.~(\ref{eq:timesrc}) and (\ref{eq:spatialeq}) of the main text.

\section{Low orders of the expansion}
\label{sec:low}

Expanding the closed forms above in $\rM$ and $\rQ^2$ gives each current order by order as a finite sum of basis functions, whose momentum-space form is Eq.~\eqref{eq:Bexpl}. Table~\ref{tab:low} lists the coefficients through second order. For vectors we write the coefficient of $x^i$, i.e.\ each entry $B_{n,j}$ of a vector stands for $B^i_{n,j}$. The orders $(0,0)$ are $B_0$ for $1/\sqrt{-g}$ and $B^i_3$ for $\calE^i$, and zero otherwise. The entries reproduce the low-order currents of the main text, e.g.\ $\Tm^0{}_0|^{0,1}=-2B_{6,1}$ in \Mref{eq:first}. The charge-dependent parts of $1/\sqrt{-g}$ and $\calE^i$ are proportional to $\mathcal{F}[\delta r^2\cdots]$ and vanish at $r=\rb$, in agreement with the charge independence of the determinant and with Gauss's law.

\begin{table}[h]
\caption{Coefficients of $\rM^m\rQ^{2n}$ of the currents through second order. Vector entries $B_{n,j}$ stand for $B^i_{n,j}$.}
\label{tab:low}
\begin{ruledtabular}
\begin{tabular}{llllll}
 & $(1,0)$ & $(0,1)$ & $(2,0)$ & $(1,1)$ & $(0,2)$\\
\hline
$\Lambda^i$ & $-4B_3$ & $2B_4$ & $2B_4$ & $0$ & $-2B_6$\\
$1/\sqrt{-g}$ & $-2B_1$ & $\frac12(B_2-B_{4,1})$ & $\frac52B_2+\frac12B_{4,1}$ & $-B_3+B_{5,1}$ & $-\frac18B_4-\frac14B_{6,1}+\frac38B_{8,2}$\\
$d_i$ & $B_3$ & $-B_4+B_{6,1}$ & $-B_{6,1}$ & $0$ & $\frac12B_6+\frac12B_{8,1}-B_{10,2}$\\
$\calV^k$ & $-4B_3$ & $2B_4$ & $2B_4$ & $-4B_{7,1}$ & $-2B_6+2B_{8,1}$\\
$Z^k{}_k$ & $0$ & $0$ & $16B_{6,1}$ & $-16B_{7,1}$ & $16B_{10,2}-16B_{12,3}$\\
$\calD^k{}_k$ & $0$ & $0$ & $B_{6,1}$ & $-2B_{7,1}+2B_{9,2}$ & $B_{8,1}-2B_{10,2}+B_{12,3}$\\
$\calE^i$ & $0$ & $-\frac12(B_5-B_{7,1})$ & $\frac12(B_5-B_{7,1})$ & $0$ & $\frac38B_7-\frac14B_{9,1}-\frac18B_{11,2}$\\
$\Tm^0{}_0$ & $0$ & $-2B_{6,1}$ & $0$ & $4B_{7,1}$ & $B_{8,1}-B_{10,2}$\\
\end{tabular}
\end{ruledtabular}
\end{table}

\section{Borel summation}
\label{sec:borel}

With $u=\rM/r$, $v=\rQ^2/r^2$ and $\rv=\rQ^2-\rM^2$, the closed form is $1+\hf^{00}=(1+u)^4/(1+v-u^2)$. The PM series sums the terms $H_N$ of order $G^N$, and the $1/r$ series the terms $T_k\propto r^{-k}$. Both are sums of geometric sequences beyond the first terms. With $\lambda_\pm=\frac12(-v\pm\sqrt{v^2+4u^2})$, \Mref{eq:Hsol} gives
\begin{equation}
H_N=a_+\lambda_+^N+a_-\lambda_-^N\,,\qquad a_\pm=\pm\frac{(\lambda_\pm+u)^4}{\lambda_\pm^3(\lambda_+-\lambda_-)}\,,\qquad N\ge3\,,
\label{eq:S-HN}
\end{equation}
and with $r_H=(-\rv)^{1/2}$, imaginary for super-extremal charge, \Mref{eq:Trec} gives
\begin{equation}
T_k=b_+\mu_+^k+b_-\mu_-^k\,,\qquad \mu_\pm=\pm\frac{r_H}{r}\,,\qquad b_\pm=\frac{(\rM\pm r_H)^4}{2r_H^4}\,,\qquad k\ge3\,.
\label{eq:S-Tk}
\end{equation}
For sub-extremal charge $\rM\pm r_H$ are the horizons in standard coordinates. The first terms are $H_0=T_0=1$, $H_1=4u-v$, $H_2=7u^2-4uv+v^2$, $T_1=4\rM/r$ and $T_2=(6\rM^2-\rv)/r^2$.

The Borel sum of a series $\sum_Nc_N$ is $\int_0^\infty\dd t\,e^{-t}\sum_Nc_Nt^N/N!$, with the Borel variable $t$. For Eqs.~\eqref{eq:S-HN} and \eqref{eq:S-Tk} the Borel transforms are a quadratic polynomial plus exponentials, and the integrals give
\begin{equation}
\begin{aligned}
  S_{\rm PM}&=\sum_{N=0}^2\big(H_N-a_+\lambda_+^N-a_-\lambda_-^N\big)+\frac{a_+}{1-\lambda_+}+\frac{a_-}{1-\lambda_-}\,,\\
  S_{1/r}&=\sum_{N=0}^2\big(T_N-b_+\mu_+^N-b_-\mu_-^N\big)+\frac{b_+}{1-\mu_+}+\frac{b_-}{1-\mu_-}\,.
\end{aligned}\label{eq:S-Borel}
\end{equation}
The first integral converges for $\lambda_+<1$, since $\lambda_-<0$. This is $1+v-u^2>0$, i.e.\ $r^2+\rv>0$. The second converges for ${\rm Re}\,\mu_\pm<1$, i.e.\ $r>r_H$ for sub-extremal charge and all $r>0$ for super-extremal charge; for extremal charge the $1/r$ series terminates. For sub-extremal charge inside the horizon, $\lambda_+>1$ and $\mu_+>1$, and the integrals diverge. The right-hand sides of Eq.~\eqref{eq:S-Borel} are rational in $r$, with a single pole at the horizon, and continue the Borel sums through it. For $\rQ^2=\rM^2/2$ and $r=\rM/2$, for instance, $\lambda_+=1.236$, the integral up to $t$ grows as $e^{0.236\,t}$, and Eq.~\eqref{eq:S-Borel} gives $-81$, the value of $1+\hf^{00}$. A direct computation gives
\begin{equation}
S_{\rm PM}=S_{1/r}=\frac{(1+u)^4}{1+v-u^2}
\label{eq:S-Borelresult}
\end{equation}
identically. Both Borel sums thus reproduce the closed form wherever they converge, and their continuation gives it at all $r>0$.

%TC:endignore

\end{document}